\documentclass[conference, 10pt]{IEEEtran}
\IEEEoverridecommandlockouts
\usepackage{cite}
\usepackage{float}
\usepackage{amsmath,amssymb,amsfonts}
\usepackage{graphicx}
\usepackage{textcomp}
\usepackage{comment}
\usepackage{xcolor}
\usepackage{booktabs}
\usepackage{siunitx}
\usepackage{tikz}
\usetikzlibrary{shapes, arrows.meta, positioning}
\usepackage{tabu}
\usepackage{multicol}
\usepackage{multirow}
\usepackage{subcaption}
\usepackage{hyperref}
\usepackage{xurl}
\usepackage{xcolor,colortbl}
\usepackage[flushleft]{threeparttable}
\usepackage{tikz}
\usepackage{multirow} 
\usepackage[utf8]{inputenc}
\usepackage[inline]{enumitem}
\usepackage{algorithm}
\usepackage{algpseudocode}
\usepackage[color=green, textsize=footnotesize, textwidth=15mm]{todonotes}
\presetkeys{todonotes}{fancyline}{}
\usepackage[english=american,babel=false]{csquotes}

\hypersetup{
    colorlinks=true,
    linkcolor=black,
    urlcolor=black,
    filecolor=black,
    citecolor=black,
    linkbordercolor=white, 
    pdfborderstyle={/S/U/W 1}, 
}
\usepackage[flushleft]{threeparttable}
\def\BibTeX{{\rm B\kern-.05em{\sc i\kern-.025em b}\kern-.08em
    T\kern-.1667em\lower.7ex\hbox{E}\kern-.125emX}}

\begin{document}

\title{An Industry Experience on Exploring Attack Scenario Generation for Automotive Ethernet: Focus on DoIP} 

\author{
Deborah Amanor$^{1,2}$, Kuo-Yun Liang$^{2}$, Mahshid Helali Moghadam$^{2}$, Jan Tobias M\"uhlberg$^{3}$\\
$^1$University of Bristol, UK \\
$^2$Cloud and Embedded Platform, TRATON AB, Södertälje, Sweden \\
$^3$Université libre de Bruxelles, Belgium \\
\{deborah.amanor\}@bristol.ac.uk, \{kuo-yun.liang, mahshid.helali.moghadam\}@se.traton.com \\
\{jan.tobias.muehlberg\}@ulb.be

}

\maketitle
\begin{abstract}
The growth of connected vehicles creates a pressing need for in-vehicle cybersecurity solutions, particularly intrusion detection (IDS) and response systems, to address the evolving threat landscape. As attack techniques become more sophisticated, adaptive machine learning (ML)-based mechanisms are essential for detecting current and emerging threats. However, safety, cost, and ethical constraints limit the feasibility of testing diverse attack scenarios on real vehicles, which leads to a scarcity of representative attack data. To address this challenge, we present an approach for generating synthetic attack data for Diagnostics over IP (DoIP) in Automotive Ethernet networks. Using a controlled Hardware-in-the-Loop (HiL) setup, we simulate representative on-board attack scenarios and capture both benign and malicious traffic that reflects protocol behavior, payload structures, and adversarial patterns. Beyond data generation, we assess the usefulness of the resulting dataset for IDS development by extracting Indicators of Compromise (IoCs) and evaluating baseline machine-learning classifiers. The results show that the generated traffic contains distinguishable attack characteristics that can support learning-based detection. This work provides a practical foundation for data-driven security research in automotive networks to advance IDS development in connected vehicle environments.

\end{abstract}


\section{Introduction}
%Traditionally, automotive networks have relied on legacy bus-based technologies such as the Controller Area Network (CAN), FlexRay, and the Local Interconnect Network (LIN) for in-vehicle  communications\cite{Matheus2021AutomotiveEthernet,zeng7393668,aliwa3431233}. However, the in-vehicle network landscape is rapidly evolving, driven by ubiquitous digital connectivity and the growing demand for advanced vehicular functionalities such as autonomous driving, vehicle electrification, and Vehicle-to-Everything (V2X) communication\cite{Hank6513795}. As a result, vehicles have transcended their traditional roles as simple means of mobility to become complex, connected cyber-physical systems supporting real-time infotainment, remote diagnostics, and Over-The-Air updates\cite{chuanHE2026100178}. This paradigm shift necessitates network architectures that support high bandwidth, low latency, and real-time communication. To meet these demands, the automotive industry has widely adopted Automotive Ethernet (AE), as the preferred backbone for the next generation of in-vehicle networks\cite{de2024systematic}. AE offers scalability, interoperability, and high throughput while meeting the strict timing and electromagnetic interference requirements of automotive systems\cite{Matheus2021AutomotiveEthernet}.

Among the various protocols supported by Automotive Ethernet (AE), Diagnostics over Internet Protocol (DoIP) standardized under ISO 13400 plays a pivotal role in enabling both remote and in-vehicle diagnostic operations \cite{ISO13400-2-2019,johanson2011remote,lee2013extended}. Diagnostics have long been essential for Original Equipment Manufacturers (OEMs) to monitor vehicle health and performance. The shift to IP-based diagnostics now allows OEMs to gain granular, real-time insights into vehicle status, supporting predictive maintenance and improving vehicle lifecycle management. However, this shift introduces new cybersecurity challenges. 

As the boundary between in-vehicle and external networks becomes increasingly blurred, the potential for adversarial access grows. DoIP inherits the inherent vulnerabilities of TCP/IP in addition to its own protocol-specific weaknesses \cite{lindberg2011security} further expanding the vehicle’s attack surface. Given its role in facilitating safety-critical and sensitive operations, DoIP represents a high-value target for attackers seeking unauthorized control of vehicle functions. Attackers can exploit multiple entry points including telematics units, infotainment systems, and physical diagnostic interfaces to perform spoofing, denial-of-service (DoS), or fuzzing attacks \cite{kumar2026automotive}\cite{aliwa3431233}. Such attacks can lead to ECU manipulation, firmware corruption, data exfiltration, possibly compromising safety-critical components \cite{checkoway2011comprehensive,de2024systematic}. Moreover, since vehicles are physically accessible to users and potentially malicious actors, the feasibility of on-board attacks is significantly heightened posing severe risks to vehicle safety\cite{8053478}.

Recognizing these risks, regulations such as the UN Regulation No. 155 \cite{UN155} require vehicle manufacturers to implement cybersecurity measures for preventing, detecting, and responding to cyberattacks throughout the vehicle lifecycle. One promising approach to fulfilling these requirements is Machine Learning (ML)-based Intrusion Detection System (IDS). ML-based IDS offers a more adaptive solution to detecting evolving attack patterns and zero-day attacks.
%\textit{"However, these systems’ effectiveness depends on comprehensive, representative training data that includes both benign traffic and diverse attacks."} 

\paragraph{Research Problem}
The effectiveness of ML-based IDS for AE networks depends on the availability of representative datasets.  While public datasets exist for CAN, Scalable service-Oriented MiddlewarE over IP (SOME/IP)\cite{al2023intrusion} and Audio Video Bridging/Audio Video Transport Protocol (AVB/AVTP)\cite{jeong2021convolutional}, there are no publicly available datasets for DoIP. This scarcity can be attributed to the proprietary nature of diagnostic traffic, the sensitivity of real-world attack data, and the challenge of generating realistic and diverse attack scenarios. Synthetic data generation offers a practical alternative to collecting such data from production vehicles~\cite{Li2026SyntheticData}\cite{Lee2023AutomotiveDatasets}, and we adopt this approach for DoIP. 
%
%\todo{Discuss in context: \cite{Li2026SyntheticData} \cite{Lee2023AutomotiveDatasets}}
%\todo{Also distinction from \cite{luo2024vulnerability} should be made clear here already. I.e., Luo systematically explore implementation behavior to discover vulnerabilities; we go from from documented threats to selected attack scenarios, and observes consequences on actual ECU to collect traces.}
%

This industry experience paper sets out to answer the following research questions:
\begin{description}
  \item[\textbf{RQ1}:] How can we generate synthetic attack data that accurately reflects threats to DoIP-based systems?
  \item[\textbf{RQ2}:] What are the Indicators of Compromise (IoCs) from the synthetically generated attack data that distinguish attack traffic from benign traffic?
\item[\textbf{RQ3}:] To what extent can the generated dataset support ML-based intrusion detection, and how does detection vary across attack categories?
\end{description}

\paragraph{Contributions}
Our focus differs from prior DoIP vulnerability research~\cite{luo2024vulnerability,lindberg2011security}, who systematically explore implementation behaviour to discover vulnerabilities.
%We proceed from documented threats to a selected set of executable attack scenarios and observe their consequences on an actual ECU to capture traces.
This paper makes the following contributions: \\
\textbf{I.} We present a synthetic attack-data generation methodology that translates documented DoIP vulnerabilities into a selected set of executable on-board attack scenarios, enabling the generation of attack traffic that preserve authentic DoIP payload structures and timing patterns.\\
\textbf{II.} We provide a mapping between attack scenarios and observable Indicators of Compromise (IoCs), identifying features that are useful for DoIP attack detection.\\
\textbf{III.} We empirically characterize the effects of selected DoIP attacks on diagnostic communication and identify observable indicators that distinguish malicious from benign activity. By relating attack configurations, observed ECU behavior, and captured network traces, we provide a basis for evaluating the suitability and limitations of generated data for IDS training, which we assess with three baseline machine-learning classifiers. The extracted feature dataset is available at \cite{amanor2026doipids}.
%\todo{I think the dataset is an important contribution that is easy to miss in the later section.}
%\textbf{III.} We evaluate the generated dataset using a baseline machine-learning classifier to assess its suitability for IDS training.

Our results demonstrate that controlled attack execution against a real DoIP ECU can generate traffic with distinguishable indicators of malicious activity, while revealing implementation-specific vulnerabilities and limitations of baseline ML-based intrusion detection.
%\todo{I tried to rephrase III. and added a one-sentence summary of the findings.}

%\textbf{III.} We conduct Empirical characterization of DoIP attack behavior by using a baseline machine-learning classifier to assess the usefulness of the generated data.
%\todo{Possibly frame it as \enquote{Empirical characterization of DoIP attack behavior}}
 
The remainder of the paper is organized as follows: Section~\ref{Sec:Background} provides an overview of DoIP. Section~\ref{Sec:Attack_Model} presents the modeled attack scenario and identified vulnerabilities. Section~\ref{Sec:Attack_Implementation} details attack execution and synthetic data generation methodology. Section~\ref{Sec:Baseline_IDS_Evaluation} presents a simple evaluation of the dataset. The results are discussed in Section~\ref{Sec:Results}. Section~\ref{Sec:related_work} reviews related work and Section~\ref{Sec:conclusion} concludes the paper with a summary of the findings and future research directions.

%\todo{If you want to release the classifier, maybe announce this here already?}

\section{Overview of DoIP} \label{Sec:Background}
Standardized under ISO 13400, DoIP enables the transmission of diagnostic data across IP-based Ethernet networks. It follows a client–server model where diagnostic testers function as clients requesting diagnostic information, and ECUs act as servers providing responses \cite{ISO13400-2-2019}. Operating at the transport layer of the Open System Interconnection (OSI) model, DoIP uses User Datagram Protocol (UDP) for vehicle discovery and Transmission Control Protocol (TCP) for routing activation and diagnostic data communication. 

\begin{figure}[!t]
    \centering
    \includegraphics[width=1\linewidth]{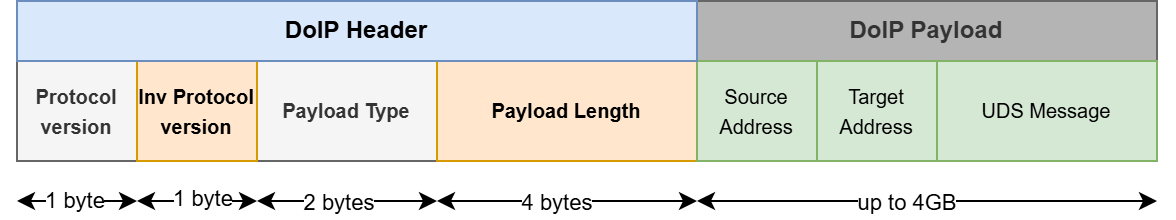}
    \vspace{-2mm}
    \caption{DoIP Packet Structure}
    \label{fig:doip_packet}
\end{figure}

The generic 8-byte header of the DoIP packet is shown in Figure \ref{fig:doip_packet}. For diagnostic communication, DoIP encapsulates application-layer diagnostic messages, typically those defined by ISO 14229 Unified Diagnostic Services (UDS) \cite{iso14229} within the payload field.

\subsection{DoIP Network.}
The DoIP network consists of several entities whose functional roles are not necessarily mapped one-to-one to physical devices, as multiple roles may coexist within a single unit. The different roles are:
\begin{enumerate}
  \item \textit{DoIP Node:} Diagnostic server accessible via DoIP. All DoIP-enabled ECUs are DoIP nodes.
  \item \textit{DoIP Gateway}: Routes DoIP messages from AE segment and other in-vehicle networks. 
  \item \textit{DoIP Edge:} Manages connectivity between the vehicle and external networks such as OEM backends or workshop environments. 
  \item \textit{Internal tester:} An on‑board diagnostic client that can request diagnostic information during vehicle runtime, without requiring an external tester. 
  \item \textit{External Tester:} An off-board diagnostic client usually a workshop tool.
\end{enumerate}

\begin{comment}
DoIP supports several network configurations:
\begin{enumerate*}[label=(\roman*)]
  \item \textit{Direct connections}, where the tester connects directly to a DoIP node via a dedicated Ethernet link;
  \item \textit{networked connections}, where both the tester and vehicle communicate through a workshop Ethernet network;
  \item \textit{wireless connections}, where communication occurs over a local wireless network.
\end{enumerate*}
\end{comment}

\subsection{DoIP Communication Phases.}
With DoIP, a number of activities have to be carried out before actual diagnostic communication takes place. As such DoIP communication is structured into three main phases:
\begin{enumerate}
    \item \textit{Vehicle Discovery:} In this phase, DoIP nodes announce their presence on the network using Vehicle Announcement Messages sent via UDP multicast.% enabling the tester to identify active DoIP entities. The tester can also actively query the network to retrieve identifiers and status information required for communication
    \item \textit{Routing Activation:} After discovery, the tester establishes a TCP connection with the target ECU to initiate diagnostic communication. %This is achieved through a routing activation request–response exchange that authorizes and confirms the diagnostic session.
    \item \textit{Diagnostic Communication:} Once the session is established, diagnostic data is exchanged between the tester and ECU over the TCP connection. %These messages typically carry UDS service requests to read data, clear faults, or execute control routines.
\end{enumerate}

\section{Attack Scenario Modeling} \label{Sec:Attack_Model}
\begin{figure*}[!t]
    \centering
    \subfloat[Threat model and attack path used in the study.\label{fig:Attack_Scenario1}]{%
        \includegraphics[width=0.46\textwidth]{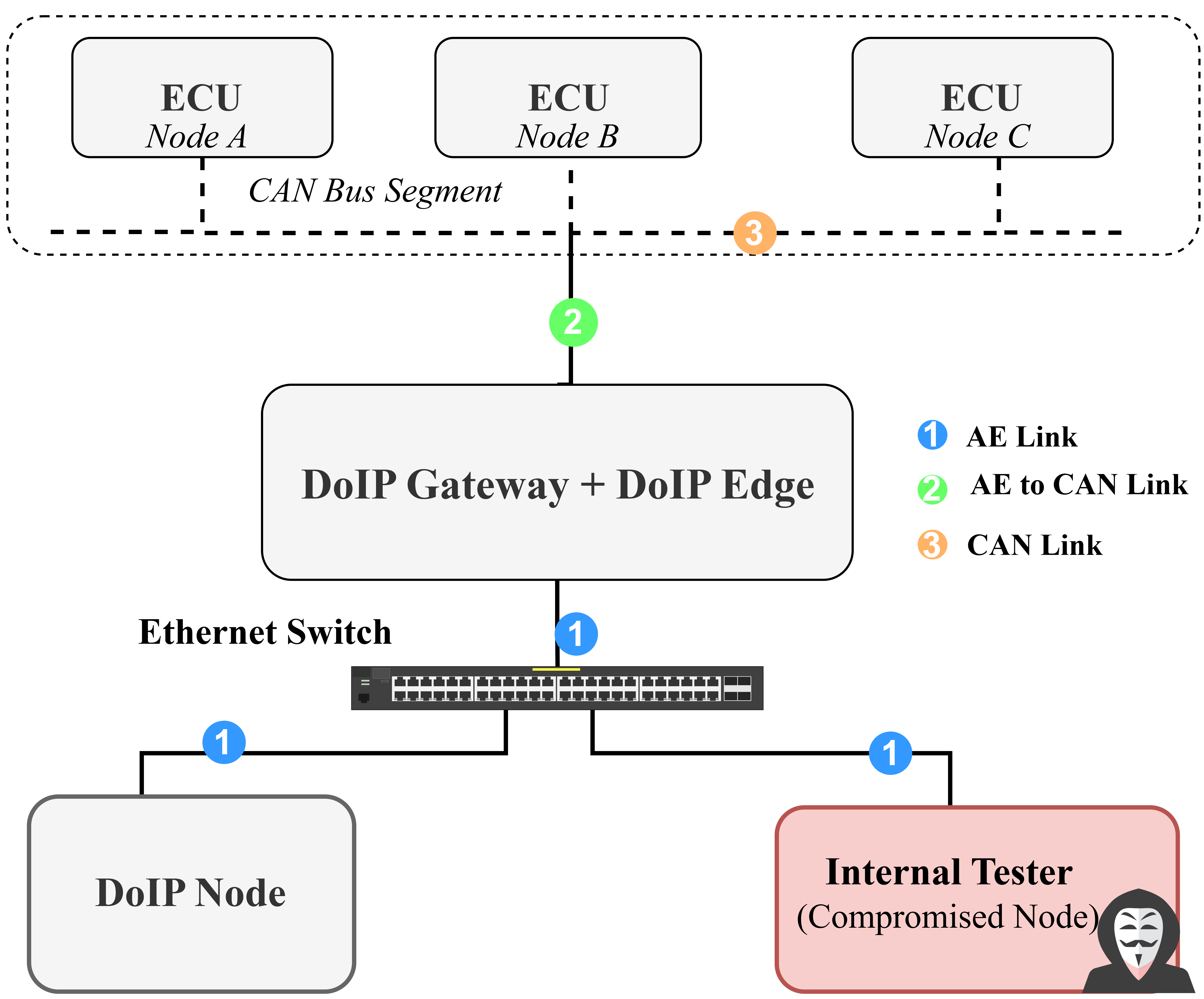}}
    \hfil
    \subfloat[HiL testbed topology used to implement the attacks.\label{fig:HiL_Setup}]{%
        \includegraphics[width=0.46\textwidth]{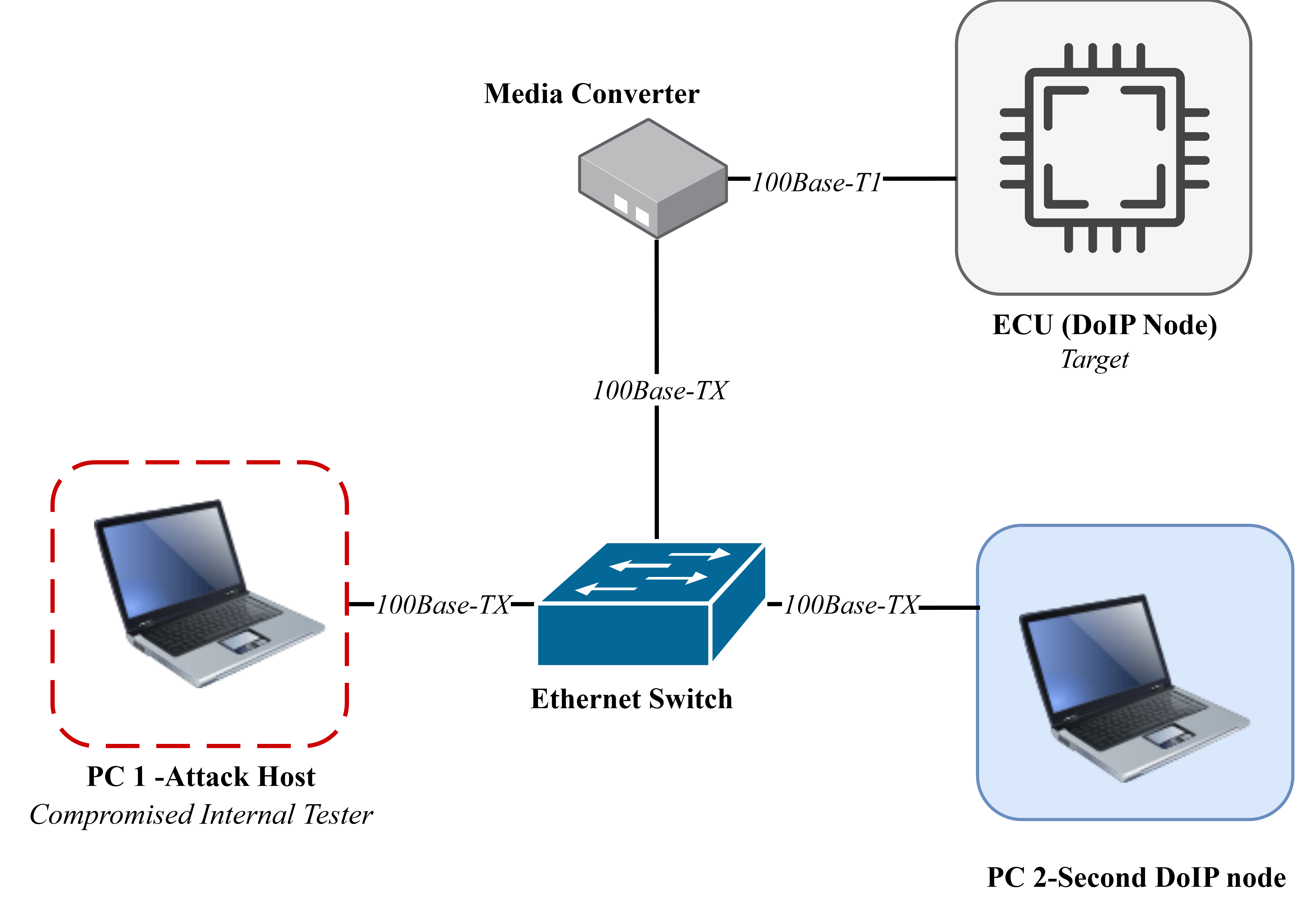}}
    \caption{Attack path and experimental setup.}
    \label{fig:Attack_Scenarios}
\end{figure*}

The threat model we considered in this study assumes a compromised Internal Tester under full attacker control. The method of compromise, whether through software vulnerabilities or malware infection is outside the scope of this work. Instead, we focus on \emph{on-board attacks}, defined as threats originating from within the vehicle's internal network. Our emphasis is on post-compromise behaviour:  how an attacker exploits the Internal Tester to target safety-critical functions. Figure~\ref{fig:Attack_Scenario1} shows the attack scenario considered in this study. 

\subsection{Attacker Objectives and Capabilities}
The attacker's overarching goal is to manipulate safety-critical vehicle functions by compromising the confidentiality, integrity, or availability of DoIP communication. To achieve this, the attacker pursues three objectives: disrupting the availability of diagnostic services, performing unauthorised diagnostic operations, and falsifying vehicle identity or status information to mislead legitimate diagnostic testers.

The capabilities of our attacker follow that of the Dolev-Yao adversary model\cite{DolevYao1056650}. The attacker resides on the same in-vehicle network as the target and can perform traffic capture, payload manipulation, packet injection, packet interception and protocol fuzzing.

\subsection{Attack Categories}
The selection of the attack categories for this study was informed by the vulnerabilities identified in prior work\cite{lindberg2011security}\cite{de2024systematic}\cite{wachter2022analysis} and the feasibility of execution on our testbed. Each category corresponds to one or more protocol-level weaknesses across the different DoIP communication phases and adjacent layers i.e. UDS.

\paragraph{Fingerprinting} An initial reconnaissance technique to identify active DoIP nodes, their roles, capabilities, and configurations. By analyzing responses to crafted requests, extracted details such as socket capacity, diagnostic readiness etc. serve as useful information to conduct subsequent attacks.

\paragraph{Spoofing} Involves impersonating other DoIP nodes by forging Vehicle Discovery Messages, Alive Check Responses or Routing Activation Requests to bypass weak identity verification mechanisms and hijack or interrupt legitimate diagnostic sessions.

\paragraph{DoS} These attacks aim to exhaust system resources or overwhelm the network stack of a DoIP node to disrupt diagnostic communication. These attacks are particularly effective in scenarios lacking rate-limiting mechanisms.

\paragraph{Fuzzing} Involves generating and sending malformed or random protocol messages to the DoIP server to trigger abnormal behavior, crashes, or unhandled exceptions in the implementation.

\begin{comment}
    
\paragraph{NDP Cache Poisoning} This attack exploits the Neighbor Discovery Protocol (NDP) in IPv6 environments. In this attack, an adversary injects forged neighbor advertisements to corrupt the NDP cache of a DoIP node. This enables traffic redirection, facilitating MitM attacks or complete service disruption through DoS. While our test environment focuses on IPv6, a similar attack is possible in IPv4 networks via ARP cache poisoning.

\end{comment}

\paragraph{Replay} The attacker captures and re-transmits legitimate DoIP or UDS messages to exploit the absence of freshness checks, gaining access to unauthorized actions and bypassing authentication.

\section{Attack Implementation and Data Generation}\label{Sec:Attack_Implementation}
The attack data was generated using a Hardware-in-the-Loop (HiL) testbed emulating a DoIP network shown in Figure \ref{fig:HiL_Setup}. The setup included an ECU running DoIP as the target, a Windows 11 host (representing a 2nd DoIP node), and a Kali Linux machine (the attacker host, representing the compromised Internal Tester), connected via an unmanaged switch. We assumed a flat, unsegmented network with minimal security controls, and all attacks were conducted over IPv6. Attack packets were crafted in Scapy using the layers doip, uds and inet6 with traffic captured using Wireshark. The details of the experimental environment are presented in Table \ref{tab:testbed}.

\begin{table}[!t]
\caption{Experimental Testbed Environment}
\label{tab:testbed}
\centering
\footnotesize
\setlength{\tabcolsep}{4pt}
\renewcommand{\arraystretch}{1.1}
\begin{tabular}{l|l}
\toprule
\textbf{Component} & \textbf{Details} \\
\midrule
Target ECU  & QNX-based DoIP ECU \\
DoIP Protocol Version & ISO 13400-2:2012 (0x02) \\
Attacker Host & Kali Linux 2025.1\\
2nd DoIP Node & Windows 11 \\
Network Switch & 100Base-TX\\
Packet Generator & Scapy v2.6.1\\
Fuzzing Tool (Defensics)  &  Test suite version 2.0.0 2022.12.1\\
Traffic Capture & Wireshark \\
\bottomrule
\end{tabular}
\end{table}

The data generation process followed three stages: (i) \textit{Packet Crafting}, (ii) \textit{Packet Injection}, and (iii) \textit{Traffic Capture}. For each scenario we captured packets across three phases in sequence: a \emph{pre-attack} phase containing normal DoIP traffic, an \emph{attack phase} which begins with the first injected packet and ends with the last for a scenario, and a \emph{post-attack} phase used to observe the effects of an attack on the target ECU. Each attack scenario was executed multiple times to confirm that its outcome was consistent and repeatable. 

Captures were stored in PCAP format and organised by attack category and sub-type (the specific attack within a category). Benign traffic was captured separately from a real vehicle performing diagnostics and labelled as benign.  
Attack captures contain a small number of benign Vehicle Announcement messages broadcast by the ECU during wakeup before packet injection; these were retained under the attack label. To support reproducibility, the packet generation parameters used for each attack, and the packet filtering criteria used during traffic analysis are shown in Table~\ref{tab:params}.
%\todo{How was benign traffic generated, or how were packets assigned benign versus malicious labels within attack captures? Or is all traffic during the attack malicious?}

\begin{algorithm}[!t]
\caption{DoIP Attack Data Generation Workflow}
\label{alg:data_generation}
\begin{algorithmic}[1]
\Require Attack scenarios $S$, parameters $P$, repetitions $R$
\Ensure Collection of PCAP traces $D$
\State $D \gets \emptyset$
\ForAll{$s \in S$}
    \For{$r \gets 1$ to $R[s]$}
        \State Configure attack parameters $P[s]$
        \State Craft attack packets for scenario $s$
        \State Start traffic capture
        \State Capture pre-attack DoIP traffic
        \State Inject attack traffic
        \State Capture attack and post-attack traffic
        \State Stop capture and save PCAP
        \State Organize PCAP by category and subtype
        \State Add PCAP to $D$
    \EndFor
\EndFor
\State \Return $D$
\end{algorithmic}
\end{algorithm}

\begin{table*}[!t]
\centering
\caption{Attack Implementation Parameters.}
\label{tab:params}
\begin{tabular}{|p{1.7cm}|p{2.6cm}|p{7cm}|p{3.6cm}|}
\hline
\textbf{Category} & \textbf{Sub-type} & \textbf{Crafted DoIP / Network Layer Parameters} & \textbf{Filtering criteria} \\
\hline
\multirow{2}{=}{Fingerprinting}
 & Vehicle discovery & Payload type: \texttt{0x0001}, \texttt{0x4001}, \texttt{0x4003} & \texttt{doip} \\
\cline{2-4}
 & UDS RDBI sweep & Payload type \texttt{0x8001}; routing activation type\ \texttt{0x00}; SA range: any \texttt{0x0F00}--\texttt{0x0F7F}; UDS DSC (\texttt{0x10}) + RDBI (\texttt{0x22}); DID loop \texttt{0x0000}--\texttt{0xFFFF} & \texttt{doip \textbar\textbar\ uds} \\
\hline
\multirow{2}{=}{Spoofing}
 & Vehicle ID resp., Entity Status \& DPMI & Payload type: \texttt{0x0004}, \texttt{0x4002}, \texttt{0x4004}; node info, power mode toggled; VIN/EID/GID/LA fixed \& varied; Src: M1--M4 & \texttt{doip.type==0x0004 \textbar\textbar\ doip.type==0x4002 \textbar\textbar\ doip.type==0x4004} \\
\cline{2-4}
 & VIN/GID master role & Raw UDP; Src: spoofed ECU IP; Dst: DoIP multicast group; port 14141\textsuperscript{\dag}; Data: forged ext-connectivity + VIN + GID & \texttt{udp.port == 14141} \\
\hline
%\multirow{2}{=}{NDP poisoning}
 %& Forged NS & ICMPv6 NS; Src IP: 2nd node; Src MAC: attacker & \texttt{icmpv6.type == 135} \\
%\cline{2-4}
 %& MAC spoof + ICMPv6 flood & ICMPv6 Echo Req.; Packet size: 1400--1500\,B; Src MAC: 2nd node & \texttt{icmpv6.type == 128} \\
%\hline
%\multirow{2}{=}{DoS -- flooding}
DoS - flooding & DoIP (VIR) flood & Payload type \texttt{0x0001}; Packet Size: 1400--1500\,B & \texttt{doip} \\
 %\cline{2-4}
% & TCP SYN & Src port: rand short; dst 13400; Src: M1--M4 & \texttt{tcp.flags.syn == 1 \&\& tcp.dstport == 13400} \\
\hline
DoS -- Session interrupt & Routing activation flood & Payload type: \texttt{0x0005}; routing activation type: \texttt{0x00}; SA: active tester's address; persistent & \texttt{doip} \\
\hline
\multirow{2}{=}{DoS -- exhaustion}
 & DoIP socket exhaustion & Payload type: \texttt{0x0005}; SA range: \texttt{0x0001}--\texttt{0x0E80} (excluding target SA); routing activation requests $>$ target max socket capacity; keep-alive loop: \texttt{0x0008} & \texttt{doip.type==0x0005 \textbar\textbar\ doip.type==0x0008} \\
%\cline{2-4}
% & TCP socket & Src port: \texttt{base+i}; dst port: 13400; flags: \textit{S} then \textit{A}; half-open connections & \texttt{tcp.dstport==13400 \textbar\textbar\ tcp.srcport==13400} \\
\hline
Fuzzing & Defensics test suite & Suite version 2.0.0; fuzzed fields: all DoIP payload types; malformed inputs: fixed, random, oversized payloads & \texttt{doip} \\
\hline
Replay & UDS authentication replay & Payload type: \texttt{0x8001}; SA range: any \texttt{0x0F00}--\texttt{0x0F7F}; UDS DSC (\texttt{0x10}, type \texttt{0x03}); UDS Authentication (\texttt{0x29}, subfunction \texttt{0x01}); data: captured client certificate + challenge & \texttt{doip \textbar\textbar\ uds} \\
\hline
\end{tabular}
\par\smallskip
\centering\footnotesize{Src IP/MAC modes (M1--M4): M1 same IP/same MAC; M2 same IP/varied MAC; M3 varied IP/varied MAC; M4 varied IP/same MAC. Unless noted, Src IP \& MAC = native attacker interface, Dst = target ECU. \textsuperscript{\dag}Multicast group port 14141 in our testbed.}
\end{table*}

\begin{comment}
    
\todo[inline]{
Suggestion:

Traffic fidelity and realism: The generated dataset combines protocol-conformant messages used in malicious sequences, deliberately malformed DoIP/UDS messages, and network-layer attacks affecting diagnostic communication. Because attacks were executed against an actual DoIP ECU, the captured traffic includes responses and observable effects produced by a real protocol implementation rather than exclusively simulated responses. The attack scenarios were selected based on documented vulnerabilities and their feasibility in the test environment. However, their execution parameters, including message rates and timing, were controlled experimentally and are not claimed to reproduce the statistical characteristics of attacks in operational vehicles. Similarly, the testbed does not reproduce the complete topology or background traffic of a production in-vehicle network.
}
\end{comment}

\subsection{Information Gathering (Fingerprinting)}
To identify active DoIP nodes and enumerate services for subsequent attacks i.e. Spoofing and DoS, we probed the network using crafted DoIP udp discovery messages. This enumeration revealed key parameters such as node functional roles, logical addresses, socket capacity, maximum data throughput, and diagnostic readiness state.

\subsection{Spoofing}
\emph{Entity Status Response spoofing.} DoIP Entity Status Responses inform diagnostic testers about a node’s functional role (e.g., gateway), TCP socket capacity and maximum data throughput. We crafted and injected forged responses, varying source IP and MAC address combinations to simulate different attack sources while maintaining DoIP header and payload formatting. Our objective was to mislead legitimate testers by injecting falsified status information into the network. %Captured traffic showed the forged messages  were indistinguishable at the protocol level from legitimate ones. This demonstrates that, in the absence of authentication or integrity protection, DoIP implementations are susceptible to accepting spoofed status information as valid.

\emph{Diagnostic Power Mode Information (DPMI) spoofing}. DPMI messages indicate an ECU’s current power state, such as whether it is ready for diagnostic communication or not. In this attack, we crafted DPMI responses with varying IP and MAC addresses, toggling the power mode information between ready (\texttt{0x01}) and not ready (\texttt{0x00}), to distort the tester's perception of the ECU's power state and disrupt maintenance or update procedures. The target ECU accepted the spoofed power mode values without errors or warnings.

\emph{VIN/GID Master spoofing.} The VIN/GID Master is responsible for broadcasting vehicle identity parameters (VIN, GID, EID) to all DoIP nodes. We forged synchronization messages with falsified identity fields and injected them into the legitimate multicast group. We varied the VIN, GID, and connectivity state fields while preserving correct DoIP packet format. The spoofed packets appeared indistinguishable from genuine messages in packet captures and successfully overwrote the VIN, GID, and EID values on the DoIP node.

\subsection{Denial of Service (DoS)}
We executed three classes of DoS attacks. 

i) \emph{High-rate flooding:}  We exploited the lack of authentication and rate-limiting in the vehicle discovery phase by repeatedly sending high rate Vehicle Identification request messages varying the packet sizes. %We also sent ICMPv6 Echo floods and TCP SYN floods at high frequency with large packet sizes (within the 1500-byte MTU limit) to saturate the ECU's processing and connection-handling capacity.

ii) \emph{Session interruption:} In this scenario, the 2nd DoIP node acted as a legitimate tester in active diagnostic communication with the target ECU. We sent repeated Routing Activation
Requests using the same source address as the actively communicating legitimate tester to interrupt legitimate diagnostic communication.

iii) \emph{DoIP socket exhaustion:} We sent Routing Activation Requests with arbitrary source addresses and maintained each accepted session through periodic Alive Check Responses, keeping sockets open indefinitely consuming all concurrently supported DoIP sockets. In our testbed the configuration was set to five. This technique applies to other configurations regardless of the maximum socket capacity set. 

%iv) \emph{TCP socket exhaustion:} we initiated multiple TCP handshakes but left connections in \texttt{FIN-WAIT} state by acknowledging the \texttt{SYN-ACK} without properly closing sessions. Both techniques successfully occupy available sockets and TCP connections, blocking legitimate diagnostic requests.

\subsection{Fuzzing}
Using the Defensics~\cite{defensics2025} fuzzing tool, we sent malformed inputs to the target ECU's DoIP implementation. We used custom test cases in the tool and fuzzed the message types in each DoIP communication phase individually: Vehicle Identification Request, Routing Activation Request, Alive Check, Entity Status and DPMI, and DoIP Service Primitive, together with UDS-over-DoIP services (i.e. Diagnostic Session Control, Request File Transfer, Request Communication Control, and Clear Diagnostic Information). We also sent combined and random-payload cases targeting the DoIP header handler, including oversized messages beyond the ECU's 5\,MB maximum data size.
%Fuzzing the Routing Activation, Diagnostic Session Control, Request File Transfer, and Request Communication Control messages crashed and killed the DoIP process, requiring an ECU restart. In these cases the handler returned an out-of-memory NACK message before the crash, indicating memory exhaustion. Once crashed, the ECU stopped responding to both UDP discovery and TCP diagnostic requests until restarted.

\subsection{Replay}
We tested whether replaying a previously valid UDS authentication certificate could bypass authentication and grant unauthorized access to protected UDS services. We extracted a valid certificate from normal diagnostic traffic and retransmitted it to the ECU to access restricted diagnostic functions. This attack assessed whether the ECU validates certificate freshness.

\section{Baseline Binary Classifier}\label{Sec:Baseline_IDS_Evaluation}
To assess the suitability of the generated attack data for intrusion detection,  we trained a baseline binary classifier using the models: logistic regression, random forest and SVM. The aim was to assess whether the generated attack traffic contains distinguishable patterns that can be learned by an IDS to support meaningful detection. 

We extracted 12 features from the raw PCAP detailed in Table~\ref{tab:dataset_features}, labelling benign traffic as 0 and attack traffic as 1. We deliberately excluded IP and MAC addresses as features because the simple nature of our testbed would cause the model to learn testbed configuration rather than genuine attack behaviour. Due to the large number of flooding packets generated, we randomly sampled the data to 20,000 to prevent it from dominating the dataset. Categorical fields were one-hot encoded expanding the 12 features to 41. Numeric fields were standardised, and the models were evaluated using 5-fold stratified cross-validation. The metrics: accuracy, precision, recall and F1-score are used for evaluation. % The extracted feature dataset is available at \cite{amanor2026doipids}.

%\todo[inline]{I think there is high risk of data leakage between the folds here, and then the classifier may learn the particular characteristics of a specific that attack execution rather than generalizable indicators of, e.g.,  socket-exhaustion attacks. Thus, the evaluation design does not establish what the score measures beyond the ability to distinguish packets drawn from the same collection of attack executions. Let's explicitly frame it as an exploratory assessment of packet-level separability, not an estimate of generalization performance. This is still a really nice result but we should acknowledge limitations.}

\begin{table}[!t]
\caption{Extracted Features}
\label{tab:dataset_features}
\centering
\footnotesize
\renewcommand{\arraystretch}{1.1}
\begin{tabular}{|p{0.28\columnwidth}|p{0.62\columnwidth}|}
\hline
\textbf{Feature} & \textbf{Description} \\
\hline
Protocol Version & DoIP protocol version. \\
\hline
Inverse Version & Bitwise inverse of the protocol version. \\
\hline
Payload Type & Identifies the DoIP message type. \\
\hline
Payload Length & Payload length declared in the DoIP header. \\
\hline
Frame Length & Size of the captured packet (bytes). \\
\hline
Inter-arrival Time & Time elapsed since the preceding packet. \\
\hline
Source Address & 16-bit Logical address of the message source. \\
\hline
Has Source Address & Indicates whether a source address is present. \\
\hline
Target Address & 16-bit Logical address of the message destination. \\
\hline
Has Target Address & Indicates whether a target address is present. \\
\hline
NACK Code & Negative acknowledgement code. \\
\hline
Has NACK Code & Indicates whether a NACK code is present. \\
\hline
Label & Traffic class: benign (0) and attack (1). \\
\hline
Category & Attack category or benign traffic. \\
\hline
\end{tabular}
\end{table}

\section{Results and Discussion}\label{Sec:Results}

The testbed generated 57 PCAP files contain 788,832 DoIP packets captured across all phases. Table~\ref{tab:dataset} provides the distribution of captured traffic by attack scenario. Excluding the high-volume flooding attacks, whose large packet volumes would otherwise dominate and skew the composition, 36\% of packets originated from benign captures and 64\% from attacks.

\begin{table}[!t]
\centering
\caption{Distribution of Generated Dataset}
\label{tab:dataset}
\begin{tabular}{l|r|r}
\toprule
\textbf{Category} & \textbf{PCAP Files} & \textbf{DoIP Packets} \\
\midrule
Normal Data  & 5  & 56,457 \\
\midrule
Fingerprinting & 2  & 11,702 \\
Spoofing  & 30 & 8,208 \\
%NDP Cache Poisoning  & 2  & 1,196 \\
DoS (Flooding) & 1 & 631,544\\         
DoS (Socket Exhaustion)  & 2  & 5,581 \\
DoS (Session Interruption)  & 1  & 14,515 \\
Fuzzing  & 15 & 60,533 \\
Replay  & 1  & 292 \\
\bottomrule
\end{tabular}
\end{table}

%oneline summary answering Rqs
\subsection{Attack Success Summary.}
Out of all the executed attacks, socket exhaustion, fuzzing and session interruption were the most effective. These attacks caused DoIP service disruption and for fuzzing, required manual intervention (i.e. ECU reboot) to recover. In the socket exhaustion attacks, all available TCP\_Data sockets on the DoIP node were consumed. Subsequent connection attempts resulted in the response message \texttt{"Routing Activation Denied because all concurrently supported TCP\_Data sockets are registered and active"}. 

The session interruption attack inhibited the legitimate tester from diagnostic communication, until the attack was stopped and diagnostic communication was resumed. The fuzzing attack successfully exhausted the DoIP memory handler, causing the DoIP process to fail. The system reported \texttt{"message too large"} NACK initially, followed by complete memory exhaustion and subsequent inability to process any DoIP communication.

The flooding attacks however, were unsuccessful in disrupting service. Traffic analysis showed that oversized Vehicle Identification Request packets exceeding the 1500-byte MTU were dropped at the network layer and did not reach the target ECU, and thus had no observable impact on DoIP service availability. Table~\ref{tab:attack-success} summarizes the attack outcomes.

\begin{table*}[!t]
\centering
\caption{Summary of Attack Scenarios and Outcomes}
\label{tab:attack-success}
\renewcommand{\arraystretch}{1.2}
\footnotesize
\begin{tabular}{p{3cm}cp{3.5cm}p{3.3cm}p{3.3cm}}
\toprule
\textbf{Attack} & \textbf{Outcome} & \textbf{Targeted Effect} & \textbf{Failure Points} & \textbf{Recovery Method} \\
\midrule
DoS (Socket Exhaustion) & Successful & Failure to initiate new diagnostic sessions & None observed & Terminate attack to release occupied sockets \\
Fuzzing & Successful & System crash; ECU unresponsive to DoIP requests & None observed & ECU restart \\
Spoofing & Successful & Forged vehicle discovery messages accepted as valid & None observed & None \\
DoS (Session Interruption) & Successful & Legitimate tester unable to communicate & None observed & Stop attack traffic \\
Fingerprinting & Successful & Disclosed diagnostic and network information & None observed & None \\
DoS (Flooding) & Fail & DoIP service disruption & Oversized packets dropped; malformed traffic rejected & None \\
Replay & Fail & Authentication bypass; unauthorized access to protected UDS services & Certificate freshness validation & None \\
\bottomrule
\end{tabular}
\end{table*}

\subsection{Traffic Fidelity and Realism, RQ1}

The generated dataset combines protocol-conformant messages used in malicious sequences and deliberately malformed DoIP/UDS messages. Because attacks were executed against an actual DoIP ECU, the captured traffic includes responses and observable effects produced by a real protocol implementation rather than exclusively simulated responses. However, the attack execution parameters, including message rates and timing, were controlled experimentally and are not claimed to reproduce the statistical characteristics of attacks in operational vehicles. %Similarly, the testbed does not reproduce the complete topology or background traffic of a production in-vehicle network.

\subsection{Indicators of Compromise (IoCs), RQ2}
Each attack category revealed traces in the captured traffic that distinguish malicious DoIP activity from legitimate diagnostic communication. These IoCs informed the feature extraction for the dataset evaluation, and are mapped to each attack in
Table~\ref{tab:attack_iocs}. We define these IoCs because they deviate from a normal DoIP entity's behaviour, which uses stable identity fields, well-formed messages, and low volumes of diagnostic request traffic. For instance, a single routing activation holds a session for five minutes before termination in our configuration, so the repeated activations seen in session interruption and socket exhaustion are anomalous as several routing activation requests are made within this period, as are the varying identity
fields in spoofing and the malformed headers in fuzzing. The reliability of these IoCs varies as malformed packets and unsolicited responses provide strong indicators of compromise, whereas frequency and identity-based indicators may be evaded by attackers that carefully pace traffic or accurately forge identifiers.

\begin{table}[!t] 
\centering 
\caption{Key IoCs per attack} \label{tab:attack_iocs} 
\footnotesize
\begin{tabular}{p{2.3cm}p{5.4cm}}
\toprule
\textbf{Attack} & \textbf{Key IoCs} \\ 
\midrule 
Fingerprinting & High-frequency discovery requests; excessive UDS probing; short packet inter-arrival times \\ 
\midrule
Spoofing & Conflicting VIN/GID/EID/logical addresses; varying source IP/MAC addresses; unsolicited diagnostic responses \\ 
\midrule 
Session interruption & Repeated Routing Activation Requests within an active session reusing an active tester's source address; repeated Routing Activation failures \\ 
\midrule 
Socket exhaustion & High-frequency Routing Activation Requests; repeated activation failures; persistent Alive Check messages; connection-denied responses \\ 
\midrule 
Fuzzing & Malformed DoIP headers; invalid payload lengths; unexpected payload types; unexpected ECU communication failures or loss of responsiveness \\ 
\midrule 
Flooding & High-frequency Vehicle Identification Requests; abnormal payload sizes; short packet inter-arrival times \\
\midrule
Replay & Retransmitted UDS authentication (\texttt{0x29}) certificate/challenge matching previously captured exchanges\\
\bottomrule 
\end{tabular} 
\end{table}

\subsection{Baseline Classifier Evaluation, RQ3}
Table~\ref{tab:model_comparison} shows the performance of the three classifiers. Random forest achieved the best overall performance, with an F1-score of 0.994, followed by SVM and logistic regression. Logistic regression achieved the lowest recall as it struggled to detect fingerprinting and replay attacks (see Table~\ref{tab:per_attack}).

\begin{figure}[!t]
\centering
\includegraphics[width=0.9\linewidth]{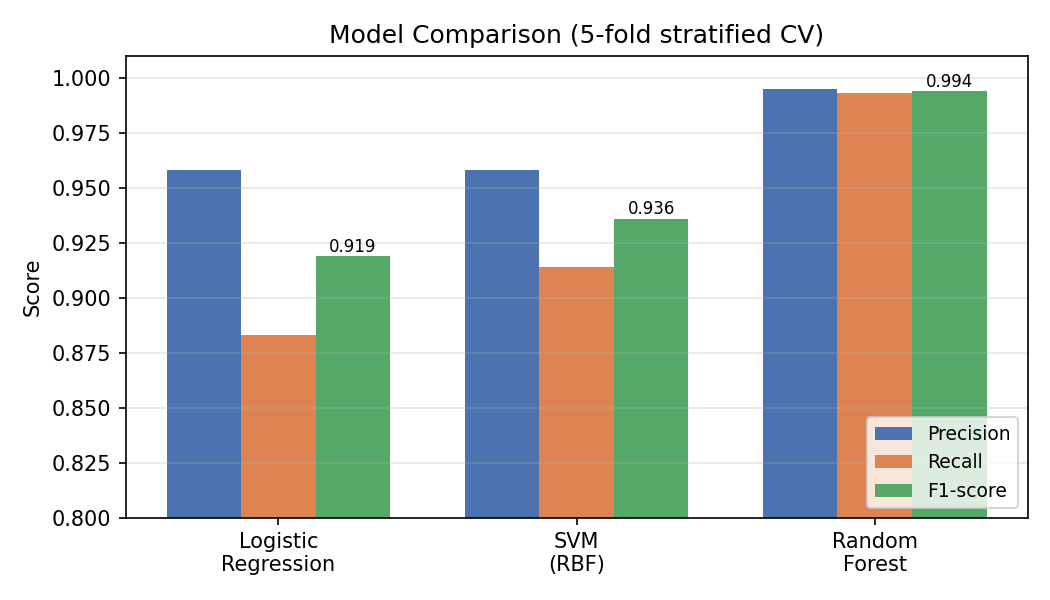}
\caption{Precision, recall, and F1-score across the three classifiers.}
\label{fig:model_comparison}
\end{figure}

\begin{figure}[!t]
\centering
\includegraphics[width=0.9\linewidth]{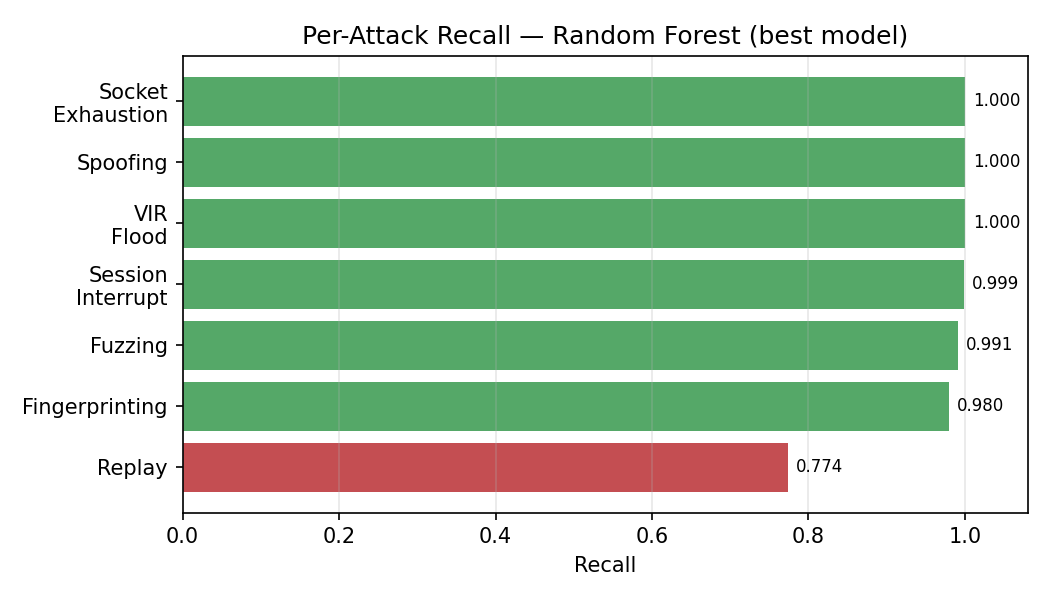}
\caption{Per-attack recall for the best-performing model Random Forest.}
\label{fig:rf_perattack}
\end{figure}

Figure~\ref{fig:model_comparison} compares the overall performance of the three classifiers, while Figure~\ref{fig:rf_perattack} shows the per-attack recall of the best-performing model. Replay still remained the most challenging one for the best-performing model (Random Forest) and also SVM. This lower performance is likely related to the comparatively small number of replay packets available for training and evaluation. Logistic regression and SVM also struggled to detect fingerprinting attacks, likely because fingerprinting maintains the same protocol structure as benign DoIP traffic, closely resembling legitimate communication, making it more difficult to distinguish from benign packets.

The results demonstrate that the generated attack data contains meaningful signals that can support machine learning-based intrusion detection.

\begin{table}[!t]
\centering
\caption{Model Evaluation Scores}
\label{tab:model_comparison}
\footnotesize
\begin{tabular}{l|c|c|c|c}
\toprule
\textbf{Model} & \textbf{Accuracy} & \textbf{Precision} & \textbf{Recall} & \textbf{F1-score} \\
\midrule
Logistic Regression & 0.894 & 0.958 & 0.883 & 0.919 \\
SVM (RBF)           & 0.914 & 0.958 & 0.914 & 0.936 \\
Random Forest       & \textbf{0.992} & \textbf{0.995} & \textbf{0.993} & \textbf{0.994} \\
\bottomrule
\end{tabular}
\end{table}

\begin{table}[!t]
\centering
\caption{Per-Attack Recall by Model}
\label{tab:per_attack}
\footnotesize
\begin{tabular}{l|c|c|c}
\toprule
\textbf{Attack} & \textbf{Logistic Reg.} & \textbf{SVM (RBF)} & \textbf{Random Forest} \\
\midrule
Socket Exhaustion   & 1.000 & 1.000 & 1.000 \\
Spoofing            & 1.000 & 1.000 & 1.000 \\
VIR Flood           & 1.000 & 1.000 & 1.000 \\
Session Interrupt   & 1.000 & 1.000 & 0.999 \\
Fuzzing             & 0.955 & 0.957 & 0.991 \\
Fingerprinting      & 0.048 & 0.362 & 0.980 \\
Replay              & 0.291 & 0.260 & 0.774 \\
\bottomrule
\end{tabular}
\end{table}

\subsection{Limitations }
Although diverse attack scenarios were captured, the dataset exhibits an imbalance between attack and benign traffic. This imbalance reflects the study’s emphasis on attack diversity rather than creating a fully balanced dataset. 

The baseline evaluation was performed using packet-level stratified cross-validation which may place correlated packets from the same attack execution in both training and validation folds, potentially inflating classifier performance. The results should therefore be interpreted as an exploratory assessment of packet-level separability within the  dataset, rather than evidence of generalization performance.

The dataset is also limited to the evaluated DoIP implementation and selected attack scenarios, which may not reflect emerging threats or other vehicle environments. Future work will investigate more representative traffic conditions and evaluate generalization using independent attack executions.

%\subsection{Limitations and Future Work}
%Although diverse attack scenarios were captured, the dataset exhibits an imbalance between attack and normal traffic. This imbalance reflects the study’s emphasis on attack diversity rather than creating a fully balanced dataset. Also, The high performance from the baseline classifier partly reflect similarities between packets from the same capture appearing across training and validation folds.The evaluation therefore validates that the generated traffic is separable rather than demonstrating the performance of a deployable IDS. Moreover, the dataset reflects current DoIP implementations and known attack techniques; therefore, emerging threats or future protocol evolutions may not be fully captured. Despite these limitations, the dataset provides a practical foundation for developing and evaluating ML-based IDS for DoIP networks.

\section{Related Work}\label{Sec:related_work}
Early security analysis of DoIP was conducted by Lindberg~\cite{lindberg2011security} on a draft version of the protocol, highlighting critical weaknesses such as the absence of authentication, integrity checks, and encryption. Ajin et al.~\cite{7530357} extended this work by examining DoIP within modern Ethernet-based in-vehicle networks, noting that while Ethernet improves diagnostic capabilities, DoIP remains vulnerable to unauthorized access due to weak integrity mechanisms and lack of encryption. Building on these findings, Wachter and Kleber~\cite{wachter2022analysis} performed formal security verification using the Tamarin prover, confirming design flaws that enable denial-of-service, information leakage, and unauthorized diagnostics. Further practical analysis by Matsubayashi et al.~\cite{matsubayashi2021attacks} demonstrated attacks on UDS over DoIP, including authentication bypass and MitM session hijacking, underscoring the need for stronger session management and access control. More recently, Luo et al.~\cite{luo2024vulnerability} introduced model learning to infer DoIP state machines without source code access, enabling detection of exploitable state transitions and logic flaws. These collectively identified vulnerabilities directly informed the selection of attacks modeled in our study. 

Despite extensive vulnerability research on DoIP, work on synthetic attack data generation remains limited. Existing efforts focus on other automotive Ethernet protocols. For instance, Al-Khatib~\cite{al2023intrusion} developed an IDS for SOME/IP using a Python-based traffic generator to produce labeled normal and attack traces. Similarly, Jeong et al.~\cite{jeong2021convolutional} generated synthetic AVTP traffic to train a CNN-based IDS, while Shibly et al.~\cite{shibly2023feature} applied semi-supervised learning to augmented AVTP and gPTP datasets. Most recently, Hellemans et al.~\cite{Hellemans11391856} introduced CarDS, a multi-protocol labeled dataset capturing both CAN and AE traffic from a real commercial vehicle, yet it does not include DoIP traffic, leaving the gap in DoIP-specific attack datasets unaddressed.

Lee et al.~\cite{Lee2023AutomotiveDatasets} identified limitations in the diversity and realism of existing automotive IDS datasets, while Li et al.~\cite{Li2026SyntheticData} highlighted challenges in generating representative synthetic traffic. Model-based security testing~\cite{Sommer2023ModelBasedTesting} provides a systematic approach to deriving executable test scenarios. Recent CAN dataset studies~\cite{Verma2024ROAD,Lampe2024CANTrainTest,Kidmose2025CANSleuth} further highlight the importance of attack diversity and representative data for IDS evaluation. Building on these findings, our work focuses on generating DoIP-specific attacks by executing documented attack scenarios in a HiL testbed.

\begin{comment}
    
\todo{Discuss general value of the apporach in the context of data generation and model-based approaches: \cite{Li2026SyntheticData} \cite{Lee2023AutomotiveDatasets} \cite{Sommer2023ModelBasedTesting}}
\todo{Then link this to recent work in automotive IDS: \cite{Verma2024ROAD} \cite{Lampe2024CANTrainTest} \cite{Kidmose2025CANSleuth}}
%
\end{comment}

\section{Conclusion}\label{Sec:conclusion}
This paper presents an approach to generating synthetic DoIP attack data for automotive Ethernet IDS research. Using a Hardware-in-the-Loop testbed, we executed fingerprinting, spoofing, fuzzing, denial-of-service, and replay attacks against a real ECU, capturing attack traffic and observed effects. We identified indicators of compromise associated with each attack category. An exploratory evaluation using three baseline ML classifiers demonstrated distinguishable patterns within the generated traffic, supporting its potential use for IDS research. Future work will extend the dataset to additional diagnostic services, multi-ECU topologies, and more representative in-vehicle traffic conditions.

\section*{Acknowledgments}
This work has been supported by the research project PreSuccess and by Vinnova Sweden's Innovation Agency through the research project INTERSTICE (INTelligent sEcuRity SoluTIons for Connected vEhicles) under Grant Number 2024-00661.

We used Anthropic’s Claude for coding assistance, value cross-checking, and manuscript editing. The authors designed the study, ran the experiments, verified all results, and take full responsibility for the paper.

\bibliographystyle{IEEEtran}
\bibliography{reference}

\end{document}